\documentclass{iopjournal}

\usepackage{amsmath,amssymb,amsfonts}
\usepackage{graphicx}
\usepackage{bm}

\usepackage{booktabs}
\usepackage{abstract}
\usepackage{titlesec}
\usepackage{enumitem}
\usepackage{microtype}

\definecolor{RED}{rgb}{0,0,0}
\newcommand{\rev}[1]{#1}

\newcommand{\new}[1]{{#1}}

\newcommand{\rr}[1]{#1}
\newenvironment{rrblock}{}{}
\newcommand{\cc}[1]{#1}

\begin{document}

\articletype{Paper} 

\title{Phase Transitions Controlled by Data Correlation and Dimensionality in Diffusion Models}

\author{Mun Dae Kim} 

\affil{College of Liberal Arts, Hongik University, Sejong 30016, Korea}


\email{mundkim@gmail.com}


\begin{abstract}
\begin{rrblock}
Diffusion-based generative models have achieved remarkable empirical success,
yet their macroscopic theoretical structure remains insufficiently understood.
We construct a mean-field thermodynamic framework for \cc{diffusion models} in which the
posterior distribution of the clean data becomes an infinite-range Ising model
in an external field given by the noisy observation, which itself acts as a
self-consistent field.
From this posterior we derive the free energy, entropy and specific heat of the
reverse process and find a second-order phase transition 
with spontaneous symmetry breaking at a critical time
$t_c$, a jump in the specific heat and mean-field critical exponents.
We show that the critical time is a variance of the data\cc{:} for binary data with $D$
components, $t_c=\mathrm{Var}(\sum_i y_i)/D$, and for multi-level data $t_c$ is
the same variance evaluated under the posterior at zero field.
This is a fluctuation--response relation with the same structure as the
Curie--Weiss instability criterion and the thresholds of Bayes-optimal
inference.
Further,  for binary data $t_c$ increases with the data correlation strength $J$ but saturates at
$D$, whereas the critical temperature of the conventional infinite-range Ising
model diverges.
Moreover, for any data distribution the thermodynamic entropy is given by the
Kullback--Leibler divergence between the posterior and the data distribution,
so that it measures the information about
the clean data gained from the noisy observation.
These results link the statistics of the data directly to the time scale of
symmetry breaking during denoising\cc{,} with implications for the design of noise
schedules in generative models.
\end{rrblock}
\end{abstract}

\section{Introduction}
\bigskip

Generative diffusion models have recently emerged as a leading technology in artificial intelligence, capable of producing high-fidelity data through a gradual reverse-denoising process \cite{SohlDickstein2015,Ho2020,Song2021,Dhariwal2021,Rombach2022}.
Their operation rests on two stochastic processes: a forward process that
gradually corrupts data with Gaussian noise, and a learned reverse process that
reconstructs the original data distribution from pure noise.
Despite their empirical success, a unified macroscopic theoretical framework
describing their global behavior remains lacking.
This study offers a new perspective on this complex process by framing it within the principles of equilibrium statistical mechanics.
By defining entropy and free energy functionals derived from the underlying stochastic dynamics\new{,} we construct a thermodynamic description of diffusion models at the mean-field level and theoretically demonstrate that  the reverse process in generative diffusion models is analogous to a second-order phase transition\new{} characterized by spontaneous symmetry breaking and critical behavior.

Theoretical analyses often focus on the stochastic
differential equation (SDE) or score-matching
perspectives~\cite{song2019score,anderson1982reverse}, which
provide microscopic descriptions but do not address the emergent
collective structure of the reverse process. A thermodynamic or
statistical-mechanical viewpoint, capable of identifying
macroscopic order parameters and phase boundaries, has only
recently begun to be
explored~\cite{ambrogioni2025thermo,Raya,Yu,Sclocchi,BiroliNC,Ghio,Biroli}.
\new{In particular,} a thermodynamic framework \new{that} maps the denoising process onto a statistical-mechanical
system and identifies a phase-transition-like structure has been proposed~\cite{ambrogioni2025thermo,Raya}.

In this study, building on that framework, we map the reverse-denoising
process onto an infinite-range Ising model and identify the noisy observation
$x_i$, rather than the clean variable $y_i$, as the self-consistent mean field.
By the Tweedie--Robbins identity~\cite{robbins1956,efron2011tweedie}, the
reverse drift steers $x_i$ toward the posterior mean of $y_i$, so that the
self-consistency condition $x_i=\langle y_i\rangle$ follows from the structure
of the reverse process itself.
\begin{rrblock}
Our main example is a data distribution $P_0$ over $D$ binary components with a
single collective correlation strength $J$, which is fixed and does not depend
on the diffusion time.  The entropy and critical-time formulas are then
extended to general  data distributions.
Within this framework we obtain three results.

First, the critical time is given exactly by a variance of the data.
For general multi-level data,
$t_c=(1/D)\mathrm{Var}_{\tilde P'_0}\big(\sum_{i=1}^D y_i\big)$, where
$\tilde P'_0(\mathbf y,t)$ is the posterior at zero field \cc{evaluated at $t=t_c$}, and for
binary data the same variance is evaluated under the normalized data distribution.
This is a fluctuation--response relation~\cite{Kubo1966,Chaikin1995}: at zero
field the linear response of the posterior mean to the noisy observation is
set by the fluctuations of the clean data, and the disordered solution becomes
unstable when this response, fed back through the self-consistency condition,
reaches unity.
The same structure underlies the Curie--Weiss theory of
ferromagnetism~\cite{Stanley1971} and the instability thresholds of
Bayes-optimal inference~\cite{Zdeborova2016,Lesieur2017}, and $t_c$ coincides
with the speciation time of diffusion models identified in
Ref.~\cite{BiroliNC}.

Second, for binary data the variance form gives the bound \cc{$1\le t_c<D$ for finite $J$}:
$t_c$ increases from $t_c=1$ for uncorrelated data to $t_c\to D$ as
$J\to\infty$.
In the conventional infinite-range Ising model, by contrast, the critical
temperature diverges as $J\to\infty$; here stronger correlation lengthens the
critical time only up to the number of data components.

Third, for any data distribution the thermodynamic entropy of the posterior is
given by the Kullback--Leibler divergence~\cite{KL1951,Cover2006} between the
posterior and the data distribution.
This gives the entropy an information-theoretic meaning~\cite{Jaynes1957}.
For binary data $S=D\ln 2-D_{\rm KL}\big(P(\mathbf y|\mathbf x,t)\,\|\,\tilde P_0(\mathbf y)\big)$,
and for $t>t_c$ the entropy saturates at $D\ln 2$, where the posterior relaxes to
the data distribution, while its total change between $t=t_c$ and $t\to 0$
counts the information carried by the clean data, decreasing from $D\ln 2$ for
uncorrelated data to $\ln 2$ for perfectly correlated data.
The coupling $J$ thus interpolates between $D$ independent bits and a single
bit whose time scale is stretched by a factor $D$.

The ordered phase ($t<t_c$) corresponds to the concentration of the reverse
process around specific data modes, and the disordered phase ($t>t_c$) to the
high-entropy diffuse regime, so that the transition at $t_c$ marks the onset of
mode localization during denoising.
Beyond diffusion models, the model is a solvable example of a general
principle: when an inference process feeds its own estimate back as an input,
the onset of order is set, through a fluctuation--response relation, by the
fluctuations of the order parameter in the absence of information.
The same principle governs the Curie--Weiss ferromagnet, the detectability
thresholds of Bayes-optimal inference and the speciation transition of
diffusion models, which our results place in a single thermodynamic framework
with an explicit free energy, entropy and specific heat.
\end{rrblock}

The remainder of this paper is organized as follows.
Section~\ref{sec:framework} introduces the thermodynamic framework and derives
the partition function from the posterior distribution of the diffusion model.
Section~\ref{sec:meanfield} presents the mean-field analysis for $D=1$ and
$D=2$ binary data\rev{,} including the free energy landscape, entropy, and specific
heat.
Section~\ref{sec:general} treats arbitrary $D$ binary data, expresses the entropy by the
Kullback--Leibler divergence and derives $t_c$ as a variance  for general data. 
Section~\ref{sec:conclusion} concludes.

\section{Thermodynamic Framework}
\label{sec:framework}
\bigskip

\subsection{Forward and Reverse Diffusion Processes}
\medskip

Our approach begins by deriving the partition function for the system, which allows us to apply a mean-field approximation to find a self-consistent solution. This reveals that the model's time parameter, $t$, plays a role equivalent to temperature in a physical system. As this effective temperature decreases, the system undergoes a phase transition at a critical time $t_c$, characterized by symmetry breaking. To validate this framework, we calculate the critical exponents that describe the system's behavior near the critical point.

The forward diffusion process corrupts a data point \new{$\textbf{y}$} by
\begin{equation}
    \textbf{x}(t+dt)=\textbf{x}(t)+\sigma \bm{\omega} (t)\sqrt{dt},
    \label{eq:forward}
\end{equation}
where $\bm{\omega}(t)$ is Gaussian white noise and $\sigma$ is the noise standard
deviation.
The marginal distribution at time $t$ is
\begin{equation}
p_t(\textbf{x})=\new{\frac{1}{(2\pi t\sigma^2)^{D/2}}}\int P_0(\textbf{y})e^{-\|\textbf{x}-\textbf{y}\|^2/2t\sigma^2}d\textbf{y},
    \label{eq:marginal}
\end{equation}
where $P_0(\textbf{y})$ is the initial data distribution.
The reverse process is governed by
\begin{equation}
\textbf{x}(t-dt)=\textbf{x}(t)+\sigma^2\bm{\nabla}\ln p_t(\new{\textbf{x}})\new{\,dt}+\sigma\bm{\omega}(t)\sqrt{dt}.
\label{eq:reverse}
\end{equation}

\subsection{Hamiltonian and Partition Function}
\medskip

The joint distribution factorizes as
$p_t(\textbf{x},\textbf{y})=p(\textbf{y}|\textbf{x},t)p_t(\textbf{x})=p(\textbf{x},t|\textbf{y})P_0(\textbf{y})$ with
$p(\textbf{x},t|\textbf{y}) = N(\textbf{y},t\sigma^2\textbf{I})$\new{, and}
the posterior probability is
\begin{eqnarray}
P(\textbf{y}|\textbf{x},t)&=&\new{\frac{1}{p_t(\textbf{x})(2\pi t\sigma^2)^{D/2}}}e^{-\frac{\|\textbf{x}-\textbf{y}\|^2}{2t\sigma^2}+\ln P_0(\textbf{y})}.
\label{eq:posterior}
\end{eqnarray}
We introduce  the partition function, $Z(\textbf{x},t)=\int e^{-{\cal H} (\textbf{y};\textbf{x},t)}d\textbf{y}$ with Hamiltonian ${\cal H} (\textbf{y};\textbf{x},t)=\frac{\|\textbf{x}-\textbf{y}\|^2}{2t\sigma^2}-\ln P_0(\textbf{y})$, given by
\begin{eqnarray}
Z(\textbf{x},t)=\frac{1}{N}\int e^{-\beta\sum^D_{i=1}\left(\frac12 y_i^2-x_i y_i+\frac12 x_i^2\right)+\frac{J}{2D}\left(\sum^D_{i=1}y_i\right)^2} \prod^D_{i=1}[\delta(y_i+1)+\delta(y_i-1)]d\textbf{y},
\label{Z}
\end{eqnarray}
where we define the \rev{effective} inverse temperature $\beta \equiv 1/(t\sigma^2)$,
$J$ parameterizes inter-component correlations,  and $D$ denotes the number of data components, not the spatial dimension of a lattice.
We take the initial data distribution over  a binary data manifold with $D$ dimensions
({\it i.e.}, $D$  binary components $y_i=\pm 1$) as
\begin{equation}
    P_0(\textbf{y}) =\frac{1}{N}e^{\frac{J}{2D}\left(\sum^D_{i=1}y_i\right)^2}
\prod^D_{i=1}[\delta(y_i+1)+\delta(y_i-1)],
    \label{eq:prior}
\end{equation}
\rev{which does not depend on the diffusion time $t$\new{.}}
\new{Here} we set the prefactor $N=2^{-D}Z_0$, so $P_0(\textbf{y})$ satisfies $\int P_0(\textbf{y})d\textbf{y}=2^D$. Then  we have
\begin{eqnarray}
Z_0 = \sum_{k=0}^{D}\! { }_D C_{k}e^{ \frac{(D\!-\!2k)^2}{\! 2D}J},
\label{Z0}
\end{eqnarray}
where ${}_DC_k$ is the binomial  coefficient with $k$,  the number of $-1$'s in $\{y_i\}$,
and  for $J=0$,  $P_0(\textbf{y})$ reduces to \new{the} uniform counting measure.
\rev{We denote by $\tilde P_0(\textbf{y})=P_0(\textbf{y})/2^D$ the normalized
data distribution, $\int\tilde P_0(\textbf{y})d\textbf{y}=1$, and by
$\langle\cdots\rangle_{\tilde P_0}$ averages over it.}
The overall normalization of $Z(\textbf{x},t)$ only shifts  entropy $S$ by a $t$-independent constant and leaves  magnetization $M$, critical time $t_c$, and specific heat $C$ unchanged.
The resulting partition function $Z(\textbf{x},t)$ \rev{has the form of that of an
infinite-range Ising model in the external field $x_i$}.
The  expected value of the \new{total clean variable}, $\langle\sum^D_{i=1}y_i\rangle=\int(\sum^D_{i=1}y_i) P(\textbf{y}|\textbf{x},t)d\textbf{y}$, \new{is} given by
\begin{eqnarray}
\langle\sum^D_{i=1}y_i\rangle=\frac{1}{Z(\textbf{x},t)}\int \sum^D_{i=1}y_i e^{-{\cal H} (\textbf{y};\textbf{x},t)}d\textbf{y}.
\label{yi}
\end{eqnarray}

\subsection{Effective Field Identification}
\label{sec:distinction}
\medskip

In the partition function of Eq.~\eqref{Z}, the noisy observation $x_i$ enters
linearly through the coupling term, $-\beta x_i y_i$, exactly as an external
magnetic field $h_i=x_i$ would couple to a spin $y_i$ in a conventional Ising
Hamiltonian.
This is not merely a formal analogy. Here, $x_i$ is the quantity actually presented
to the reverse process at time $t$, and it is precisely the variable on which
the score function $\nabla \ln p_t(\mathbf{x})$ is evaluated in
Eq.~\eqref{eq:reverse}.
By the well-known Tweedie--Robbins identity relating the score of a
Gaussian-corrupted density to the posterior mean of the uncorrupted
signal~\cite{robbins1956,efron2011tweedie}, the reverse drift satisfies
 $   \mathbf{x} + \sigma^2 t\, \nabla \ln p_t(\mathbf{x})
    = \mathbb{E}[\mathbf{y}|\mathbf{x}, t],$
so that the score-driven update in Eq.~\eqref{eq:reverse} is, at every instant,
steering $x_i$ toward the posterior mean of the clean data $y_i$ conditioned on
the current noisy observation.
This identity underlies modern score-based and diffusion samplers, where the
score network is routinely reinterpreted as a Gaussian denoiser returning
$\mathbb{E}[\mathbf{y}|\mathbf{x},t]$~\cite{efron2011tweedie,kim2021noise2score,chung2022diffusion}.
Consequently, $x_i$ is not a latent auxiliary variable but the
externally imposed, self-averaging field generated by the denoising
trajectory itself. It plays for the reverse process exactly the role that an
external magnetic field plays for spins, while the spins $y_i$ remain
the microscopic degrees of freedom being ordered.

In the standard infinite-range Ising model, the spin $y_i$ itself is required to attain the mean-field value. 
Under this convention, the critical temperature diverges as $J \to \infty$.
Treating $x_i$, rather than $y_i$, as the object that attains the mean-field
value $M$ is  the choice consistent with the actual computational
structure of the reverse process.
While $y_i$ is the unobserved configuration being inferred,
$x_i$ is what the network sees and acts on.
\rev{The self-consistency condition is thus given by $x_i=\langle y_i\rangle=M$.}

\section{Mean-Field Analysis}
\label{sec:meanfield}
\bigskip

\subsection{One-Dimensional Model ($D=1$)}
\medskip

\begin{figure}[t]
\vspace{0cm}
\hspace{3cm}
\includegraphics[width=0.6\linewidth]{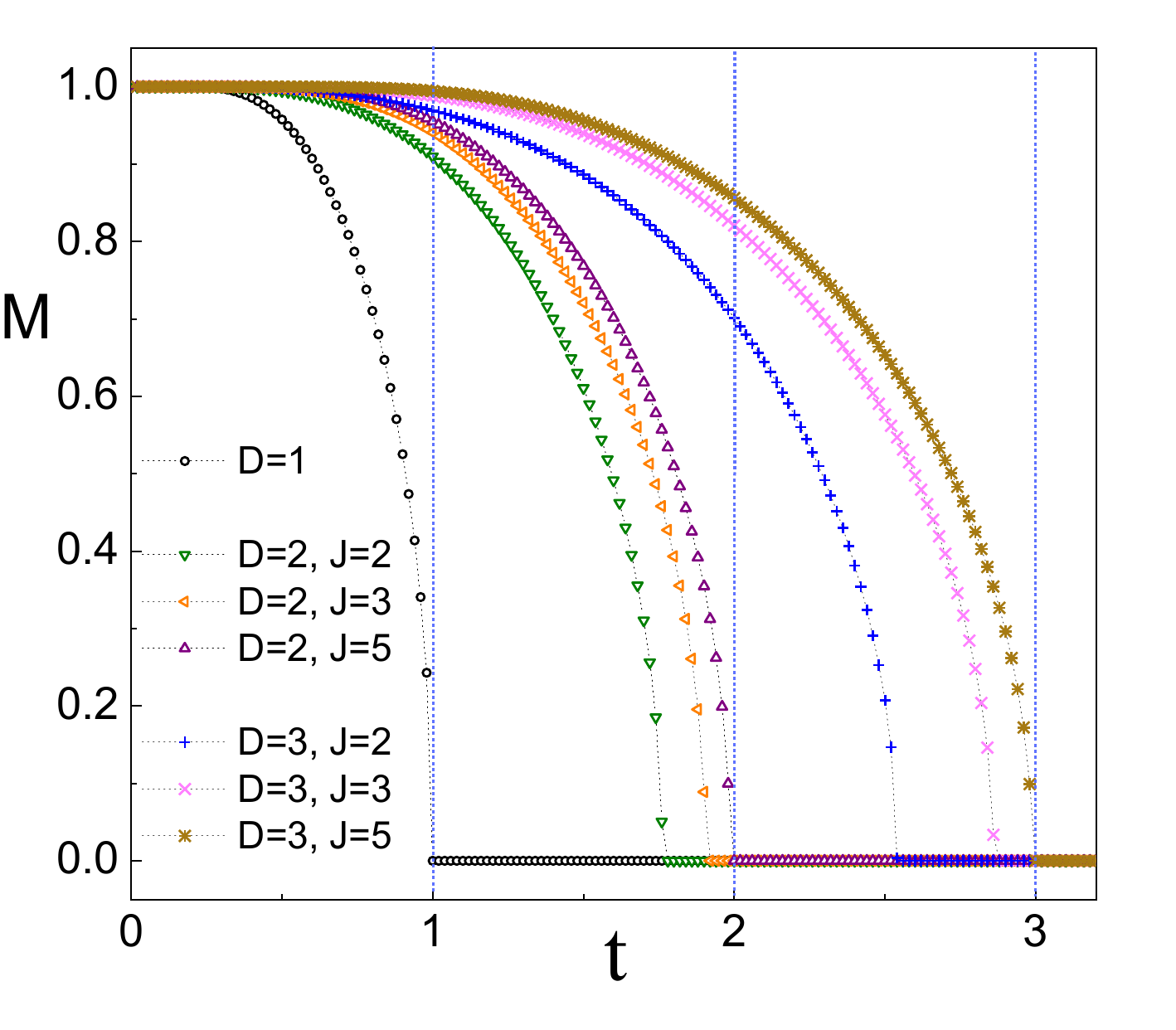}
\vspace{-0.5cm} \caption{ Magnetization $M$  as a function of time for
several values of dimension $D$ and the correlation
strength $J$ for binary data. For $D=1$  the magnetization
drops to zero at critical time $t_c=1$. For $D=2(3)$, the critical
time approaches $t_c$=2(3) as the correlation strength $J
\rightarrow \infty$. } \label{Mfig}
\end{figure}

For $D=1$ single-component model for binary data, the partition function in Eq. (\ref{Z}) is given by
\begin{equation}
    Z(x,t) = 2\,e^{-\frac{1}{2}\beta(1+x^2)}\cosh\beta x.
    \label{eq:Z1d}
\end{equation}
The  expected value of the \new{clean variable} $y$ \new{is obtained} from Eq. (\ref{yi})
as
\begin{eqnarray}
\langle y\rangle&=&\frac{1}{Z(x,t)}\int y\frac{1}{N} e^{-\beta\left(\frac12 y^2-xy+\frac12x^2\right)+\frac{J}{2}y^2}[\delta(y+1)+\delta(y-1)]dy\nonumber\\
&=&\tanh\beta x,
\end{eqnarray}
where $N=e^{J/2}$.
With the self-consistency condition, $x=\langle y\rangle=M$,
we  have the  equation for the order parameter $M$,
\begin{equation}
    M = \tanh\beta M,
    \label{eq:sc1d}
\end{equation}
yielding a nontrivial solution for $t < t_c$.
Setting $\sigma^2 = 1$ so that $\beta = 1/t$,
\cc{we show in Fig.~\ref{Mfig}} the magnetization $M$ for $D=1$ as a function of time, \new{which drops sharply to zero} at the critical point $t_c$.

The free energy $F = -\beta^{-1}\ln Z$ gives
\begin{equation}
    F(x) = \tfrac{1}{2}(1+x^2)
    - \beta^{-1}\ln\bigl(2\cosh\beta x\bigr).
    \label{eq:F1d}
\end{equation}
Above $t_c$ the free energy $F(M)$ has a single minimum at $M = 0$ (symmetric phase);
below $t_c$ it develops a double-well structure with $M = \pm M_0 \neq 0$,
signaling spontaneous symmetry breaking.
The free energy  changes from a double\new{-}well structure
to a \new{single} minimum at the critical point\new{, where} the curvature \new{at $M=0$} vanishes,
$\frac{\partial^2F(M)}{\partial M^2}\new{\Big|_{M=0}}=\new{1-\beta}=0$,
\new{giving} $t_c=1$.

\begin{figure}[t]
\centering
\vspace{-0.5cm}
\hspace{-0cm}
\includegraphics[width=0.65\linewidth]{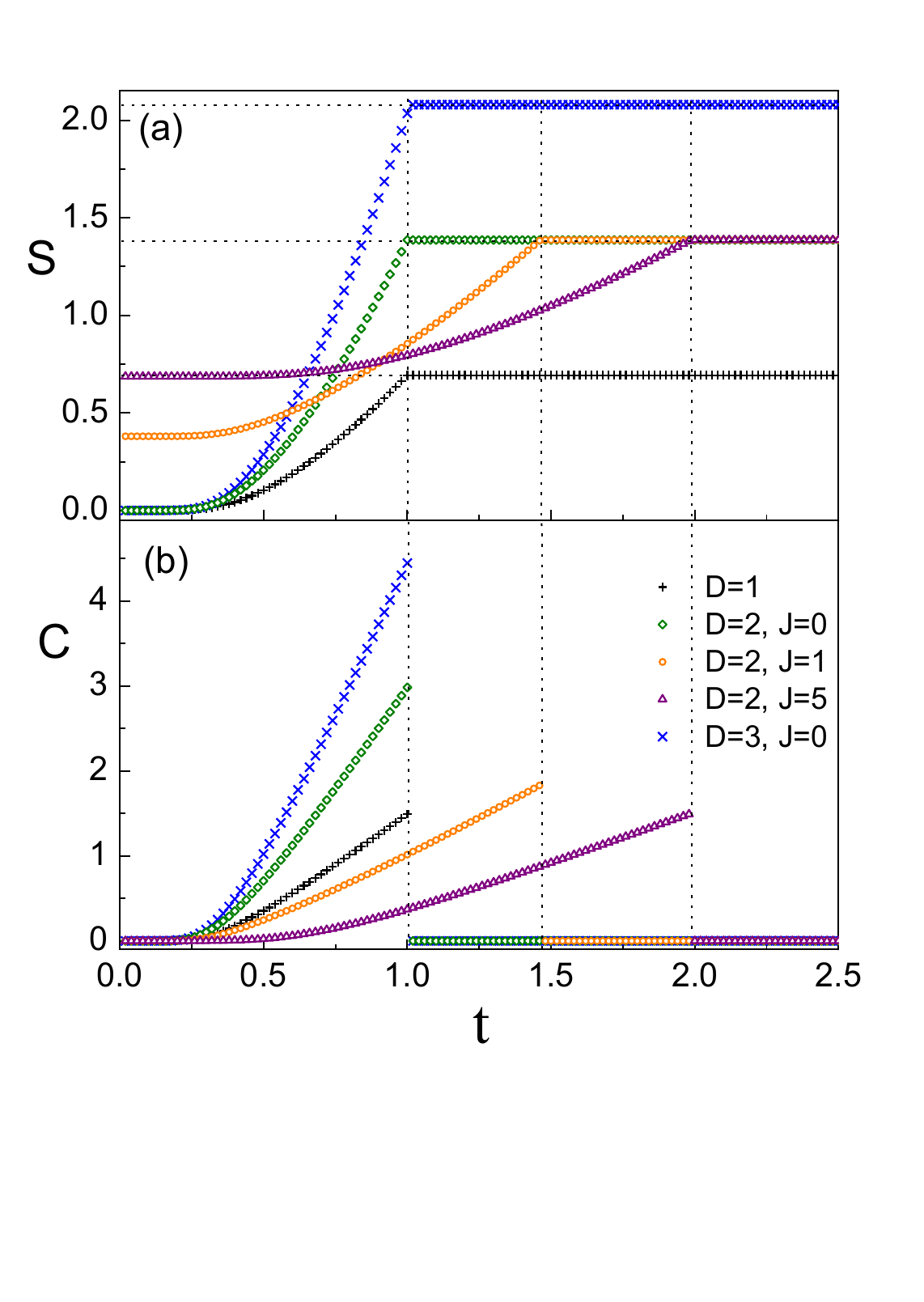}
\vspace{-2.5cm}
\caption{(a) Entropy, $S$, and (b) specific heat, $C$, for several \rev{values
of dimension $D$ and the correlation strength $J$ for binary data.
For $t>t_c$ the posterior coincides with the data distribution,
$D_{\rm KL}=0$, and the entropy saturates to $S=D\ln 2$ ($\ln 2$, $2\ln 2$,
$3\ln 2$ for $D=1,2,3$), independent of $J$.
As $t\to 0$, $S\to D\ln 2+\ln\tilde P_0(\uparrow\cdots\uparrow)$, which vanishes
for $J=0$ and approaches $(D-1)\ln 2$ as $J\to\infty$.
The specific heat shows a finite jump at the critical point, $\Delta C=1.5D$
for $J=0$ and $\Delta C\to 1.5$ as $J\to\infty$,}
a hallmark of the mean-field second-order phase transition.
}
\label{SCfig}
\end{figure}

The entropy $S = -dF(M)/dt$ is given by
  $  S = \ln 2 - M^2/t + \ln\cosh\!\left(M/t\right)$
\cc{as} shown in Fig.~\ref{SCfig}(a). \new{Above the critical time} ($t>t_c$)
the entropy saturates at $S=\ln 2$ since \rev{for $M=0$ the posterior coincides
with the data distribution and both states are equally probable}. With this entropy representation and  Eq. (\ref{eq:sc1d}) we can obtain the specific heat $C = t(dS/dt) = -MdM/dt$
exhibiting a jump discontinuity at $t_c = 1$
as shown in Fig. \ref{SCfig}(b), a hallmark of the second-order phase transition.

The critical exponents can be obtained by
expanding the free energy with an external field $h$ around $M \approx 0$:
$    F(M) \approx 1/2 - t\ln 2
    + [(t - t_c)/2t]M^2
    + (1/12t^3)M^4 - hM.$
Setting $\partial F(M)/\partial M = 0$
for $h = 0$, the order parameter below $t_c$ scales as
\rev{$M\simeq\sqrt{3}\,t\,(-\tau)^{1/2}$} with $\tau \equiv t - t_c$,
yielding $\tilde\beta= 1/2$.
For $h\neq 0$ the susceptibility $\chi = (\partial h/\partial M)^{-1} \sim |\tau|^{-1}$ gives $\gamma = 1$.
For the specific heat   $C \sim |\tau|^{-\alpha}$, we note that
the finite jump discontinuity $\Delta C = C(t_c^-) - C(t_c^+)$ at the critical point
in Fig.~\ref{SCfig}(b) is associated with $\alpha = 0$ (jump type) in
the classification of second-order phase transitions.
We can obtain $C(t^-_c)=-MdM/dt|_{t=t^-_c}=1.5$ with \rev{$M^2\simeq3t^2(t_c-t)$} and thus the jump $\Delta C_{D=1}=1.5$.
The mean-field Ising universality class is indeed characterized by a finite
jump in $C$ at the critical point~\cite{goldenfeld1992lectures}.
With $\alpha = 0$, $\tilde\beta = 1/2$, and $\gamma = 1$, the
Rushbrooke scaling relation, $\alpha + 2\tilde\beta + \gamma = 2$, is satisfied,
confirming consistency with mean-field universality.

\subsection{Two-Dimensional Model ($D=2$)}
\medskip

For $D=2$ two-component model for binary data, the partition function is given by
\begin{align}
    Z = \frac{2}{N}\,e^{-\beta(1 + \frac{x_1^2+x_2^2}{2})}
   \Bigl[e^{J}\cosh\beta(x_1+x_2)
   + \cosh\beta(x_1-x_2)\Bigr]
    \label{eq:Z2d}
\end{align}
with $N=(e^J+1)/2$.
The expected value of the state variables is given from Eq. (\ref{yi}) as
$\langle y_1\rangle\pm\langle y_2\rangle=\int(y_1\pm y_2)\frac{1}{Z} e^{-{\cal H} (\textbf{y};\textbf{x},t)} d\textbf{y}.$
If we set $\langle y_{1(2)}\rangle=m_{1(2)}$,
the self-consistency condition requires $x_{1(2)}=m_{1(2)}$.
Defining $M = (m_1 + m_2)/2$ and $m = (m_1 - m_2)/2$, the self-consistent equations are:
\begin{align}
    M &= \frac{e^{J}\sinh 2\beta M}
         {e^{J}\cosh 2\beta M + \cosh 2\beta m},
    \label{eq:M2d}\\
    m &= \frac{\sinh 2\beta m}
         {e^{J}\cosh 2\beta M + \cosh 2\beta m}.
    \label{eq:m2d}
\end{align}
\new{The physical solution of these coupled equations is} $m = 0$,
i.e., $m_1=m_2=M$, \new{which follows from the symmetry $y_1\leftrightarrow y_2$} of the initial distribution in Eq. (\ref{eq:prior})
and \new{from} the \rev{`ferromagnetic' term, $+(J/2)y_1y_2$,} in the partition function
of Eq. (\ref{Z}).
In Fig.  \ref{Mfig} we show $M$ for several values of $J$,
where the critical point $t_c \to 2$ as $J \to \infty$.

We can get the free energy, $F=-\beta^{-1}\ln Z$, with $m = 0$ as
\begin{align}
F(M)=-\frac{1}{\beta}\left[2\ln2-\beta\left(1+M^2\right) +\ln\frac{e^{J}\cosh2\beta M+1}{e^J+1}\right].
\label{FE2}
\end{align}
The entropy $S=-dF/dt$ can be obtained with Eq. (\ref{eq:M2d}) as
\begin{eqnarray}
S&=&2\ln 2-2\beta M^2+\ln\frac{e^J\cosh(2\beta M)+1}{e^J+1}.
\label{2DS}
\end{eqnarray}
In Fig. \ref{SCfig} we show the entropy $S$ which  saturates to $S = 2\ln 2$ for $t > t_c$, where $M=0$ and the posterior coincides with the data
distribution.

The \new{critical condition} $\partial^2 F(M)/\partial M^2\big|_{M=0} = 0$ \new{gives}
\begin{equation}
    t_c=2e^{J}/(e^J+1)
    \label{eq:tc2d}
\end{equation}
in a closed form.
In Fig. \ref{tc} we show \rev{this critical time},
where $t_c=1$ for $J=0$ and approaches $t_c=2=D$ as $J \to \infty$.
This saturation, absent in the conventional Ising mean field, is \new{a signature}
of dimension-controlled criticality.

The critical exponents are obtained similarly to the $D=1$ case.
Expanding the free energy in Eq.~(\ref{FE2}) with an external field $h$
around $M\approx 0$ and using Eq.~(\ref{eq:tc2d}), we have
$F(M)\simeq F_0+[(t-t_c)/t]M^2+(t_c/t^3)(t_c/2-1/3)M^4-hM$.
From $\partial F/\partial M=0$ with $h=0$, the magnetization near the critical
point is
$M^2\simeq 3t^2(t_c-t)/[t_c(3t_c-2)]$, i.e.,
$M\simeq\sqrt{3t_c/(3t_c-2)}\,(-\tau)^{1/2}\sim(-\tau)^{1/2}$
with $\tilde\beta=1/2$.
For $J=0$ with $t_c=1$, $M$ reduces to that of the $D=1$ case.
The specific heat is $C=t\,dS/dt=-2M(dM/dt)$
with Eqs.~(\ref{eq:M2d}) and (\ref{2DS}), so that the jump at the critical point is
$\Delta C_{D=2}=3t_c/(3t_c-2).$
For $J=0$ ($t_c=1$) this gives $\Delta C_{D=2}=3=2\Delta C_{D=1}$, and as
$J\to\infty$ ($t_c\to2$) it gives $\Delta C_{D=2}\to1.5=\Delta C_{D=1}$; the
intermediate values $\Delta C_{D=2}=1.84$ for $J=1$ and $1.51$ for $J=5$ agree
with Fig.~\ref{SCfig}(b).
Further\new{,} from the susceptibility, $\chi=(\partial h/\partial M)^{-1}\sim |\tau|^{-\gamma}$\new{,} and the specific heat\new{,} $C \sim |\tau|^{-\alpha}$, we \new{obtain} the same
critical exponents as \new{in the} $D=1$ case:  $\gamma=1$ and $\alpha=0$.

\section{General Dimension $D$}
\label{sec:general}
\bigskip

\new{For general $D$ dimensional model for binary data, the partition function in Eq. (\ref{Z}) within the mean-field approximation becomes} $ Z(\!M\!) = \frac{1}{N}e^{-\frac{\beta D(1+\!M^2)}{2}} {\tilde Z}(\!M\!)$ with
\begin{eqnarray}
   {\tilde Z}(\!M\!) =
   \sum_{k=0}^{D}\! { }_D C_{k}e^{\beta(D\!-\!2k)M \!+ \frac{(D\!-\!2k)^2}{\! 2D}J},
    \label{eq:ZD}
\end{eqnarray}
where  $k$  is the number of $-1$'s in $\{y_i\}$\new{, and we have set $x_i=M$ at the self-consistent point, as in the $D=2$ case.}
From Eq. (\ref{yi}) the equation  for the solution  $M$ in the  self-consistent mean field  approximation, $DM=\frac{1}{Z(M)}\int \sum^D_{i=1}y_i e^{-{\cal H} (\textbf{y};M)}d\textbf{y}$, becomes
\begin{eqnarray}
\label{eq:DM}
DM&=&\frac{1}{{\tilde Z}(\!M\!)}
\sum_{k=0}^{D}\! { }_D C_{k}(D\!-\!2k)e^{\beta(D-2k)M \!+ \frac{(D-2k)^2}{\! 2D}J}\\
\label{eq:s}
&=&\langle s \rangle,
\end{eqnarray}
where $\langle s \rangle$ is the \new{posterior} average of \new{the total magnetization $s=\sum_iy_i$, which takes the values} $s_k\equiv D-2k$\new{.}

The free energy $F=-\beta^{-1}\ln Z$ is represented as
\begin{eqnarray}
F(M)=D(1+M^2)/2-t\ln [{\tilde Z(M)}/Z_0]-tD\ln 2
\label{FM}
\end{eqnarray}
\new{which satisfies} $\partial F/\partial M|_t=0$ \new{at the solution of} Eq. (\ref{eq:DM}).
The entropy then becomes $S = -dF/dt=-\partial F/\partial t|_M-\partial F/\partial M|_t dM/dt=-\partial F/\partial t|_M$, resulting in
\begin{eqnarray}
S=\ln {\tilde Z}(M) -M\langle s \rangle/t-\ln N
\label{SD}
\end{eqnarray}
with Eq. (\ref{eq:s}).
We can obtain the entropy explicitly, for example $D=3$, 
\begin{eqnarray}
S_{D=3}=3\ln 2-\frac{3M^2}{t}+\ln\frac{e^{3J/2}\cosh(3M/t)+3e^{J/6}\cosh(M/t)}{e^{3J/2}+3e^{J/6}}
\end{eqnarray}
as shown in Fig. \ref{SCfig}(a).

\rev{\subsection{Entropy as a Kullback--Leibler divergence}}
\medskip

\begin{rrblock}
We now consider a general data distribution $P_0(\mathbf y)$, not restricted to
the binary data of Eq.~(\ref{eq:prior}). For discrete data the integrals run
over the configurations in the support and $P_0(\mathbf y)$ denotes the weight
of each configuration.
With  $Z(\mathbf x,t)=\int P_0(\mathbf y)e^{-\|\mathbf x-\mathbf y\|^2/2t}d\mathbf y$
and $F=-t\ln Z$, the thermodynamic entropy $S=-\partial F/\partial t$ is
\begin{eqnarray}
S=\ln Z(\mathbf x,t)+\frac{1}{2t}\langle\|\mathbf x-\mathbf y\|^2\rangle.
\label{Sgen}
\end{eqnarray}
Since $\partial F/\partial x_i=x_i-\langle y_i\rangle$, the self-consistency
condition is the stationarity condition of $F$ for any data distribution, so
that \cc{$S=-dF/dt=-\partial F/\partial t$} along the self-consistent solution as in Eq.~(\ref{SD}).
The Shannon entropy,  $S_{\rm sh}=-\int P(\textbf{y}|\textbf{x},t)\ln P(\textbf{y}|\textbf{x},t) d\textbf{y}$, of the posterior
$P(\mathbf y|\mathbf x,t)=P_0(\mathbf y)e^{-\|\mathbf x-\mathbf y\|^2/2t}/Z(\mathbf x,t)$
is
$S_{\rm sh}=-\langle\ln P(\mathbf y|\mathbf x,t)\rangle
=\ln Z(\mathbf x,t)+\frac{1}{2t}\langle\|\mathbf x-\mathbf y\|^2\rangle
-\langle\ln P_0(\mathbf y)\rangle$,
and thus $S=S_{\rm sh}+\langle\ln P_0(\mathbf y)\rangle$, i.e.,
\begin{eqnarray}
S=-\int P(\mathbf y|\mathbf x,t)\ln\frac{P(\mathbf y|\mathbf x,t)}{P_0(\mathbf y)}\,d\mathbf y.
\label{SKLgen}
\end{eqnarray}
For multi-level data in which each component takes $2q$ values, we normalize $P_0$ as in
Eq.~(\ref{eq:prior}), $\int P_0(\mathbf y)d\mathbf y=(2q)^D$, so that
$P_0=(2q)^D\tilde P_0$ with the normalized data distribution $\tilde P_0$.
The thermodynamic entropy is then given by the Kullback--Leibler
divergence~\cite{KL1951,Cover2006},
\begin{eqnarray}
S=D\ln(2q)-D_{\mathrm{KL}}\big(P(\mathbf y|\mathbf x,t)\,\|\,\tilde P_0(\mathbf y)\big),
\label{SKL}
\end{eqnarray}
which reduces to $S=D\ln 2-D_{\rm KL}$ for the binary data of
Eq.~(\ref{eq:prior}).
Since $D_{\rm KL}\ge 0$, the entropy is bounded, $S\le D\ln(2q)$.
The Kullback--Leibler divergence is the information gained from the noisy
observation relative to the data distribution, so that Eq.~(\ref{SKL}) gives
the thermodynamic entropy a direct information-theoretic
meaning~\cite{Jaynes1957}.
\end{rrblock}

\rr{For the binary data of Eq.~(\ref{eq:prior}),} the \rev{entropies} \rr{in Fig.~\ref{SCfig}(a)} saturate to $S = D\ln 2$ in the disordered phase\rev{.}
For $t>t_c$ the self-consistent field vanishes, $x_i=M=0$, so that
$\|\mathbf x-\mathbf y\|^2=D$ is the same for all configurations. The
likelihood then carries no information and the posterior reduces to the
\rev{data distribution}, $P(\mathbf y|\mathbf x,t)={\tilde P}_0(\mathbf y)$. Consequently
$D_{\mathrm{KL}}=0$ and the entropy saturates at $S=D\ln 2$, independent of $J$.
For $t\to 0$ the entropy $S(0)$ varies from $0$ to $(D-1)\ln 2$ as $J$ increases\rev{, as shown} in Fig. \ref{SCfig} (a) for $D=2$.
In this limit,   $M\to 1$ and the posterior collapses onto
the single configuration $y_1=\cdots=y_D=+1$, giving
$D_{\mathrm{KL}}=-\ln {\tilde P}_0(\uparrow\cdots\uparrow)$ and
$S(0)=D\ln 2+\ln {\tilde P}_0(\uparrow\cdots\uparrow)$.
The Kullback--Leibler divergence $D_{\mathrm{KL}}=-\ln {\tilde P}_0(\uparrow\cdots\uparrow)$ is the
information gained, relative to the \new{data distribution}, on learning the clean
configuration.
For uncorrelated data ($J=0$),
the sign of every component must be resolved separately,
${\tilde P}_0(\uparrow\cdots\uparrow)=2^{-D}$,
so the gain is maximal, $D\ln 2$, and $S(0)=0$.
For strongly correlated data ($J\to\infty$),
the prior already enforces alignment,
and only the choice between the two modes remains,
${\tilde P}_0(\uparrow\cdots\uparrow)\to 1/2$,
so the gain approaches $\ln 2$ and $S(0)\to(D-1)\ln 2$.
A larger $S(0)$ therefore does not indicate a more disordered state; it
indicates that less new information is obtained when the clean data are
recovered.

The specific heat $C=t(dS/dt)$ \new{can then} be obtained directly from the entropy $S$ in Eq. (\ref{SD}) as
\begin{eqnarray}
C=-DM\frac{dM}{dt},
\end{eqnarray}
which is shown in Fig. \ref{SCfig}(b).
The two limits of the coupling make the role of $J$ transparent.
For $J=0$ the components are independent and the model reduces to $D$
uncoupled copies of the $D=1$ model,
and the specific-heat jump is $D$ times
that of $D=1$ model, $\Delta C=D\Delta C_{D=1}$.
For $J\to\infty$ only the two fully aligned configurations survive and the
whole system behaves as a single spin. Since $\sum_ix_iy_i=\pm DM$ for these
configurations, $\langle s\rangle=D\tanh(DM/t)$ from Eq. (\ref{yi}), and the self-consistency
condition $\langle s\rangle=DM$ gives $M=\tanh(DM/t)$.
This is the $D=1$ equation $M=\tanh(M/t)$ with $t$ replaced by $t/D$, and thus
we have $t_c=D$. The entropy change across the transition,
$S(t_c)-S(0)=-\ln \tilde P_0(\uparrow\cdots\uparrow)$, approaches $\ln 2$, the
value for $D=1$. Since $C=t\,dS/dt$ is invariant under a rescaling of $t$,
the jump approaches $\Delta C=\Delta C_{D=1}$, as seen for $D=2$ and $J=5$ in
Fig.~\ref{SCfig}(b).

The coupling $J$ thus interpolates between $D$ independent bits and a single
bit whose time scale is stretched by a factor $D$.
The entropy change
$-\ln \rev{\tilde P_0}(\uparrow\cdots\uparrow)$ counts the effective number of degrees of
freedom actually carried by the data, decreasing from $D\ln 2$ to $\ln 2$ as
$J$ increases, while $t_c$ measures how long these degrees of freedom
survive the noise, increasing from $1$ to $D$.

\begin{figure}[t]
\centering
\vspace{0cm}
\hspace{-0cm}
\includegraphics[width=0.7\linewidth]{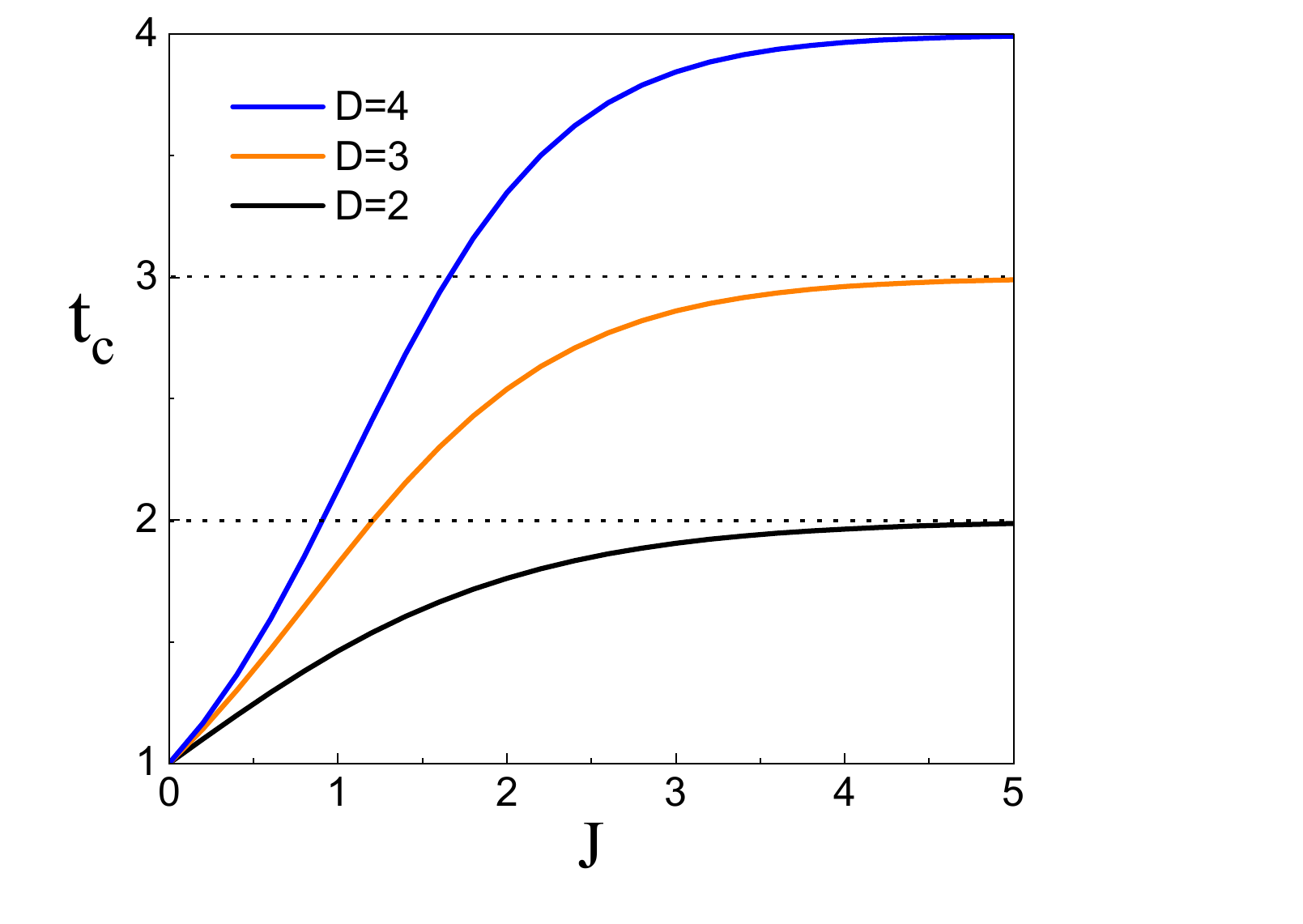}
\vspace{-0cm}
\caption{Critical time $t_c$ as a function of coupling $J$ for $D = 2, 3, 4$ binary data.
For $J=0$, $t_c = 1$ and  the critical time saturates to $t_c=D$
as $J$ goes to infinity. For intermediate $J$, the critical time $t_c$ varies within $[1, D)$.
}
\label{tc}
\end{figure}

\rev{\subsection{Critical time as a variance of the data distribution}}
\medskip

\begin{rrblock}
With the self-consistency condition $x_i=\langle y_i\rangle=M$ and
$\|\mathbf x-\mathbf y\|^2=DM^2-2Ms+\|\mathbf y\|^2$, where $s=\sum_iy_i$, the
free energy of a general data distribution can be written as
\begin{eqnarray}
F(M)=\frac{D}{2}M^2-t\ln Z'(t)-t\ln\big\langle e^{Ms/t}\big\rangle_{{\tilde P}_0'}-tD\ln\cc{(2q)},
\label{FMgen}
\end{eqnarray}
where $Z'(t)=\int {\tilde P}_0(\mathbf y)e^{-\|\mathbf y\|^2/2t}d\mathbf y$ and
$\langle\cdots\rangle_{{\tilde P}_0'}$ denotes the average over the posterior at zero
field, ${\tilde P}_0'(\mathbf y,t)=(2q)^{-D}P_0(\mathbf y)e^{-\|\mathbf y\|^2/2t}/Z'(t)$,
that is, the posterior for $\mathbf x=0$.
For data symmetric under $y_i\leftrightarrow -y_i$, $\langle s\rangle_{{\tilde P}_0'}=0$, and the
expansion in $M$ gives
$F(M)=F(0)+\frac{1}{2}\big[D-\mathrm{Var}_{{\tilde P}_0'}(s)/t\big]M^2+O(M^4)$.
The critical condition $\partial^2F/\partial M^2|_{M=0}=0$ then yields
\begin{eqnarray}
t_c=\frac{1}{D}\,\mathrm{Var}_{{\tilde P}_0'}(s),
\label{tcgen}
\end{eqnarray}
\cc{which is in general an implicit equation for $t_c$, because the zero-field
posterior ${\tilde P}_0'(\mathbf y,t_c)$ depends on $t_c$. For general multi-level data
whose levels differ in magnitude, it suppresses configurations with large
$\|\mathbf y\|$ through the factor $e^{-\|\mathbf y\|^2/2t}$.
}
For data whose norm $\|\mathbf y\|$ is the same for all configurations, such as
the binary data of Eq.~(\ref{eq:prior}) with $\|\mathbf y\|^2=D$, the constant factor
$e^{-\|\mathbf y\|^2/2t}$ is canceled in ${\tilde P}_0'(\mathbf y,t)$,
which then coincides with the normalized data distribution, ${\tilde P}_0(\mathbf y)$, and Eq.~(\ref{tcgen}) becomes explicit,
\begin{eqnarray}
t_c=\frac{1}{D}\,\mathrm{Var}_{\tilde P_0}(s)=\frac{1}{D}\langle s^2\rangle_{\tilde P_0}=\frac{1}{D}\left\langle\left(\sum^D_{i=1}y_i\right)^2\right\rangle_{\tilde P_0},
\label{tcD}
\end{eqnarray}
\rr{the variance of the total magnetization $s$ under the data distribution,
divided by $D$.
%
}
\end{rrblock}

Equation\rr{s}~(\ref{tcgen}) \rr{and (\ref{tcD}) are} fluctuation--response
relation\rr{s}~\cite{Kubo1966,Chaikin1995}.
\cc{For data of fixed norm when ${\tilde P}_0'=\tilde P_0$, for} small $M$ the posterior mean responds linearly to the field,
$\langle s\rangle\simeq\beta\,\mathrm{Var}_{\tilde P_0}(s)\,M$, with a response
coefficient set by the fluctuations of the clean data.
The self-consistency condition $\langle s\rangle=DM$ feeds this response back
through $x_i=M$ with the loop gain
$g=\beta\,\mathrm{Var}_{\tilde P_0}(s)/D=t_c/t$.
The disordered solution $M=0$ is stable for $g<1$ and becomes unstable at
$g=1$, which is equivalent to
$\partial^2F/\partial M^2|_{M=0}=D(1-g)=0$.
This is the generic mean-field instability criterion.
In the Curie--Weiss theory of ferromagnetism the same argument gives
$k_BT_c=zJ_{\rm ex}\,\mathrm{Var}_0(\sigma)$, where $J_{\rm ex}$ is the exchange
coupling, $z$ the number of neighbours and $\mathrm{Var}_0(\sigma)$ the
variance of a single spin in zero field~\cite{Stanley1971,Chaikin1995}, and
analogous thresholds set by the second moment of the prior appear in
Bayes-optimal inference~\cite{Nishimori2001,Zdeborova2016,Lesieur2017}.
In the context of diffusion models, $t_c$ coincides, in the
variance-exploding convention used here, with the speciation time of
Ref.~\cite{BiroliNC}, which is set by the largest eigenvalue of the data
covariance $\langle y_iy_j\rangle_{\tilde P_0}$. \rr{By permutation symmetry the
uniform direction is the top eigenvector with eigenvalue
$\mathrm{Var}_{\tilde P_0}(s)/D$.}

\rr{For the binary data of Eq.~(\ref{eq:prior}), Eq.~(\ref{tcD}) gives explicitly}
$ t_{c,D=3}=(3e^{4J/3}+1)/(e^{4J/3}+3)$ and
$ t_{c,D=4}=4(e^{2J}+e^{J/2})/(e^{2J}+4e^{J/2}+3)$ for $D=3$ and $D=4$, respectively,
as shown in  Fig. \ref{tc}.
The condition in Eq. (\ref{tcD}) can be written as
$   t_c=(e^{DJ/2}/DZ_0)\left[ 2D^2
+ \sum_{k=1}^{D-1} { }_D C_{k}  e^{[(D-2k)^2 - D^2]J / 2D} (D-2k)^2\right]$
with $Z_0=e^{DJ/2}\left[ 2+\sum_{k=1}^{D-1} { }_D C_{k}  e^{[(D-2k)^2 - D^2]J / 2D} \right]$  in Eq. (\ref{Z0}),
where in the limit $J \to \infty$ the exponential terms with $(D-2k)^2 < D^2$ are exponentially suppressed relative to the $k=0$ \new{and $k=D$ terms},
and we obtain
\begin{eqnarray}
t_c=D
\label{eq:tc_D}
\end{eqnarray}
as shown in Fig. \ref{tc}.
The critical time saturates \cc{at the  data manifold dimensionality} $D$ in the strong-coupling limit. On the other hand, \rr{for} $J=0$ \rr{we can obtain} $ t_c=(1/DZ_0)\sum_{k=0}^{D} { }_D C_{k}(D-2k)^2=1$ with $Z_0=2^D$.
\cc{More generally,} Eq.~(\ref{tcD}) can be written as
$t_c=(1/D)\langle(\sum_{i}y_i)^2\rangle_{\tilde P_0}=(1/D)\sum_{i,j}\langle y_iy_j\rangle_{\tilde P_0}
=1+(1/D)\sum_{i\neq j}\langle y_iy_j\rangle_{\tilde P_0}$,
where we used $y_i^2=1$ and $\sum_{i\neq j}\langle y_iy_j\rangle_{\tilde P_0}=D(D-1)\xi$
with $\xi=\langle y_iy_j\rangle_{\tilde P_0}$ for $i\neq j$, i.e.,
$t_c=1+(D-1)\xi$.
\cc{If $J=0$, there is no correlation in initial state, $\xi=0$,
so that $t_c=1$. On the other hand, if $J \rightarrow \infty$,  $\xi\rightarrow 1$ and then
    $t_c \rightarrow D$.
Since $0\le \xi<1$ for $J\ge0$, the bound $1\le t_c<D$ follows directly.}



\subsection{Discussion}
\medskip

\begin{rrblock}
The diffusion model naturally induces the self-consistency condition
$x_i=\langle y_i\rangle=M$, in which the noisy observation $x_i$ acts as an
effective field for the clean variables $y_i$.
Because the data distribution in Eq.~(\ref{eq:prior}) couples all $D$
components through the single collective variable $\sum_{i=1}^Dy_i$, the
correlated structure of the components is lost collectively rather than
component by component. All $D$ components reach $M=0$ simultaneously at a
critical time that increases with $J$ and saturates at $D$.
In the conventional infinite-range Ising model, which takes $y_i$ as the
self-consistent mean field, the critical temperature instead diverges as
$J\to\infty$, since an infinitely large noise would be needed to decorrelate
the components.

Strictly speaking, the critical point $t_c$ is a bifurcation in the
fixed-point structure of the mean-field self-consistency equation at finite
$D$.
Its identification with a thermodynamic phase transition is supported by the
replicated model of Ref.~\cite{ambrogioni2025thermo}, in which the
self-consistency condition becomes exact and the bifurcation turns into a
genuine phase transition in the limit of an infinite number of replicas.
The large-$D$ limit at fixed $J$, where $t_c$ approaches the Curie\cc{--}Weiss
susceptibility 
is left for future study.

Two of our  results do not depend on the binary form of the data.
The relation between the entropy and the Kullback--Leibler divergence,
Eq.~(\ref{SKLgen}), holds for any data distribution, and the critical time is
always set by the fluctuations of the total magnetization under the posterior
at zero field, Eq.~(\ref{tcgen}), because the fluctuation--response argument
uses only the linear response of the posterior mean to a small field around
the disordered solution.
For data of fixed norm, this posterior coincides with the data distribution,
and \cc{we expect} $t_c$ \cc{to be} set by the largest eigenvalue of the data covariance, a quantity
that can be estimated directly from the training data.
This \cc{is consistent} with the speciation time derived and tested numerically in
Ref.~\cite{BiroliNC}.

The data distribution in Eq.~(\ref{eq:prior}) is the simplest
mean-field-compatible distribution over $D$ binary variables with a single
collective correlation parameter $J$. The exponential factor favours
configurations in which all components align, and $J=0$ gives a uniform
distribution over all $2^D$ configurations.
It is a stylized but analytically tractable model of structured data that
captures the competition between noise and correlation underlying the
denoising phase transition.
Data with component-dependent couplings $J_{ij}$ are left for future work.
\end{rrblock}

\bigskip
\section{Conclusion}
\label{sec:conclusion}
\bigskip

\begin{rrblock}
In conclusion, we have constructed a mean-field thermodynamic framework for
generative diffusion models in which the posterior of the reverse-denoising
process becomes an infinite-range Ising model in an external field given by the
noisy observation, which acts as the self-consistent field.
For data with a collective correlation strength $J$, the framework captures the
key signatures of a second-order phase transition: spontaneous symmetry
breaking, a double-well free energy, a jump in the specific heat and mean-field
critical exponents satisfying the Rushbrooke relation.

We have shown that the critical time is a variance of the data. For multi-level data
$t_c=\mathrm{Var}_{\tilde P'_0}(\sum_iy_i)/D$, where
the variance is taken under the posterior at zero field \cc{at $t=t_c$, which for binary data reduces to the normalized data distribution}.
This is a fluctuation--response relation with the same structure as the
Curie--Weiss instability criterion, and $t_c$ coincides with the speciation
time of diffusion models.
For binary data $t_c$ increases with $J$ from $t_c=1$ and saturates at the
number of data components, $t_c\to D$, as $J\to\infty$, in contrast to the
diverging critical temperature of the conventional infinite-range Ising model.

We have also shown that, for 2$q$-level data distribution, the thermodynamic entropy
is given by the Kullback--Leibler divergence between the posterior and the data
distribution,  $S=D\ln(2q)-D_{\rm KL}$.
For binary data,
the thermodynamic entropy saturates at $D\ln 2$ for $t>t_c$, and
its total change between $t=t_c$ and $t\to 0$ counts the information carried by
the clean data, from $D\ln 2$ for uncorrelated data to $\ln 2$ for perfectly
correlated data.  \cc{The coupling $J$ thus interpolates between $D$ independent bits and a
single bit whose time scale is stretched by a factor $D$, as seen in both the
entropy and the specific heat.}

These results link the statistics of the data directly to the time scale of
the denoising phase transition, which may guide the design of noise schedules
in generative models.
Future directions include fluctuation corrections beyond mean field, data with
component-dependent couplings $J_{ij}$, continuous data distributions, and a
test of the variance form of $t_c$ in trained diffusion models.
\end{rrblock}


\ack{This work was supported by the National Research Foundation of Korea(NRF) grant funded by the Korea government(MSIT)(No. RS-2023-00253956), the 2023 Hongik University Research Fund, and the Korea Institute for Advanced Study (KIAS) grant funded by the Korea government.}

{\data{All data that support the findings of this study are included within the article.}}

\end{document}